\documentclass[aps,physrev,preprint,groupedaddress]{revtex4-2}
\usepackage{hyperref}
\usepackage{amsmath}
\usepackage{graphicx}

\begin{document}


\title{Human-AI co-design of a few-picometer-emittance synchrotron light source}

\author{Jinyu Wan\textsuperscript{$*,\dagger$}}
\affiliation{Institute of High Energy Physics, Chinese Academy of Sciences, Beijing 100049, China}
\affiliation{University of the Chinese Academy of Sciences, Beijing 100049, China}

\author{Yu Zhao}
\thanks{These authors contributed equally to this work.}
\affiliation{Institute of High Energy Physics, Chinese Academy of Sciences, Beijing 100049, China}
\affiliation{Spallation Neutron Source Science Center, Dongguan 523803, China}

\author{Yi Jiao}
\email[Corresponding authors: ]{wanjinyu@ihep.ac.cn}
\email[]{jiaoyi@ihep.ac.cn}
\affiliation{Institute of High Energy Physics, Chinese Academy of Sciences, Beijing 100049, China }
\affiliation{University of the Chinese Academy of Sciences, Beijing 100049, China}
\date{\today}

\begin{abstract}
Ultralow-emittance synchrotron light sources can deliver diffraction-limited hard x-rays, yet intrabeam scattering and chromatic nonlinearity constrain emittance, dynamic aperture, and lifetime. Through human--AI co-design with Brilliance, an accelerator-physics agent, we diagnosed and bypassed these bottlenecks using horizontal-field wigglers, harmonic RF, and a high-$\beta$ straight. The resulting 1.45~km, 3.5~GeV ring reaches the 10~keV diffraction limit at 1~nC across 40 user straights, with multi-millimeter local dynamic aperture and hour-level beam lifetime.
\end{abstract}

\maketitle


\noindent\textit{Introduction.---}The diffraction limit for coherent x-ray production sets a sharp physical scale for electron storage rings. At photon energy $10~\text{keV}$ ($\lambda = 0.124~\text{nm}$), transverse coherence requires electron beam emittance less than $\lambda/(4\pi) \approx 10~\text{pm}\cdot\text{rad}$. Fourth-generation multi-bend achromat (MBA) light sources have pushed horizontal emittance into the tens-of-picometers regime~\cite{einfeld2014,tavares2018,schroer2018petra,raimondi2021,liu2021,obara2025,sajaev2025,aiba2026,jiao2026}. Extending storage rings further to the few-picometer regime would bring fully coherent hard x-ray beams.

Yet this regime is guarded by an interlocking set of physical ceilings. Tighter arc focusing and denser bending suppress the natural horizontal emittance~\cite{sands1970}, while compressing the six-dimensional bunch volume amplifies intrabeam scattering (IBS)~\cite{bjorken1983,piwinski1974,bane2002}, which pumps energy back into horizontal betatron oscillations. Simultaneously, strong focusing generates large negative natural chromaticities whose correction drives sextupoles toward magnetic saturation, shrinking the dynamic aperture (DA) and severing off-momentum trajectories well inside the longitudinal radio-frequency (RF) bucket.

Navigating such coupled multi-physics frontiers exposes the limits of conventional automation. Black-box numerical optimizers and machine-learning surrogates~\cite{yang2011,edelen2020,jinyu2020} can polish magnet strengths inside a frozen topology, yet they neither explain why a design saturates nor invent structural transformations, such as new damping mechanisms or magnet relocation to bypass a physical wall. Conversely, human physicists excel at identifying conceptual turning points and rejecting non-physical compromises. However, manual exploration of linear optics and nonlinear acceptance ranges for various geometric layouts of an accelerator lattice is slow and fragmented.

In this letter, we demonstrate a distinct paradigm for human-AI co-design of a few-picometer-emittance synchrotron light source. Using Brilliance \cite{wan2026}, an autonomous research agent coupled to the particle tracking engine JuTrack~\cite{wan2025}, we systematically explored the design trade-offs of a $3.5~\text{GeV}$, $1~\text{nC}$ ring. Successive bottlenecks were bypassed via horizontal-field damping wigglers~\cite{huang2015}, harmonic RF stretching~\cite{byrd2001}, circumference scaling, and a high-$\beta$ straight. The resulting geometrically closed 1.45~km lattice delivers 40 achromatic user straights, $+5/+5$ chromaticities, $9.2 \times 5.0~\text{pm}\cdot\text{rad}$ IBS-equilibrium emittance at 250~ps rms, with $4.3~\text{mm}$ horizontal DA at its high-$\beta$ straight and Touschek lifetime near one hour.

\begin{table*}[t]
\caption{\label{tab:evolution}
Milestones in the 3.5~GeV ring designs at 1~nC per bunch. Both emittance include IBS. The rms bunch length is $\sigma_z$.
DA gives the signed on-energy transverse limits at the first-straight midpoint. MA gives the signed momentum limits. $N_{\rm cell}$ counts the cells.
$N_+$ and $N_-$ count forward and reverse bending magnets per cell, respectively.}
\begingroup
\small
\setlength{\tabcolsep}{3pt}
\begin{ruledtabular}
\begin{tabular}{@{}l r c r c c c@{}}
Design & $C$ & $\varepsilon_x/\varepsilon_y$ & $\sigma_z$
       & DA$_x$ & DA$_y$ & MA \\
$N_{\rm cell}\,(N_+,N_-)$ & (m) & (pm\,rad) & (mm)
       & (mm) & (mm) & (\%) \\
\colrule
\shortstack[l]{L1\\$40\,(9,10)$}
 & 992.0 & $28.62/2.86$ & 31
 & $\pm0.15$ & $\pm0.15$ & $-2/{+}1.5$ \\

\shortstack[l]{L2\\$56\,(13,2)$}
 & 992.0 & $17.76/0.14$ & 114
 & $-0.5/{+}0.6$ & $\pm0.7$ & $-0.875/{+}1.75$ \\

\shortstack[l]{L3\\$56\,(13,2)$}
 & 992.0 & $5.57/34.91$ & 31
 & $-0.5/{+}0.6$ & $\pm0.5$ & $-1/{+}1.75$ \\

\shortstack[l]{L4\\$48\,(13,4)$}
 & 999.8 & $9.22/0.845$ & 188
 & $\pm0.15$ & $-0.125/{+}0.1$ & $\pm0.75$ \\

\shortstack[l]{L5\\$56\,(13,2)$}
 & 999.8 & $8.97/1.92$ & 190
 & $-0.6/{+}0.675$ & $-0.525/{+}0.65$ & $-2.25/{+}4.75$ \\

\shortstack[l]{L6\\$64\,(13,2)$}
 & 1439.7 & $6.69/4.98$ & 180
 & $-1.2/{+}1.45$ & $-2.15/{+}2.2$ & $-5.375/{+}12.125$ \\

\shortstack[l]{L7\\$64\,(13,2)$}
 & 1439.7 & $9.18/4.99$ & 75
 & $-1.675/{+}1.85$ & $\pm2.15$ & $-4.75/{+}6.5$ \\

\shortstack[l]{L8\\$64\,(13,2)$}
 & 1452.7 & $9.19/4.99$ & 75
 & $-4.425/{+}4.35$ & $-2.5/{+}2.45$ & $-1.25/{+}1.875$ \\
\end{tabular}
\end{ruledtabular}
\endgroup
\end{table*}

\noindent\textit{Design workflow of human-AI collaboration.---}The physicists set the operating objectives and revised them when a candidate met one target at the expense of another. Brilliance generated candidate lattices, matched the optics, distributed the chromatic correction, and used JuTrack calculations of emittance and acceptance to select subsequent trials. The full campaign accumulated 16.6~h of active job time on a personal computer. Table~\ref{tab:evolution} summarizes the design stages from L1 to L8, and the interaction log is available in Ref.~\cite{wanjinyu2026}.

The physicists specified a 3.5~GeV ring with $C\leq1$~km, at least 36 achromatic long straight sections averaging at least 4~m, corrected chromaticities $(\xi_x,\xi_y)=(+5,+5)$, and a horizontal emittance below $10~\mathrm{pm\,rad}$ including IBS at 1~nC per bunch. These requirements are motivated by a recent study of ultralow-emittance light sources~\cite{zhao2025}, which reached the emittance requirements but failed to establish sufficient DA and momentum acceptance (MA). The initial prompt supplied no seed lattice and left the cell topology open. To implement the request for practical magnets, Brilliance bounded the gradient at 98~T/m for focusing and matching quadrupoles and at 75~T/m for the defocusing bends in the initial cells. It limited the sextupole gradient to $11\,700~\mathrm{T/m^2}$ and checked the combined field of ordinary magnets through sextupole order against 1.55~T at a reference radius of 10~mm.

Brilliance first generated mirror-symmetric multibend cells with 7, 9, or 11 main bends, exploring dispersion bumps and reverse bends. The best bare ring within the adopted field bounds, L1, had 40 cells. Each contained nine forward bends, eight interior reverse bends, and a half-length reverse bend at either end. Its natural horizontal emittance was $17.48~\mathrm{pm\,rad}$. At 1~nC, the calculated horizontal emittance reached $28.62~\mathrm{pm\,rad}$, failing to meet the $10~\mathrm{pm\,rad}$ target. 

The agent then moved to L2, which adopted conventional vertical-field damping wigglers with two different RF configurations. For each RF configuration, we define the lengthening factor as $\sigma_z/\sigma_{z,0}^{(1)}$, where $\sigma_z$ is the 1~nC equilibrium rms length and $\sigma_{z,0}^{(1)}$ is the zero-current rms length with the same lattice, fundamental frequency, and fundamental voltage. For this reference the synchronous phase is reset to compensate the radiation loss. Both L2 configurations used ideal flat-potential settings. With a 100~MHz fundamental and its second and third harmonics, the bunch reached 113.7~mm rms, 24.0 times the 4.73~mm reference. Even then, IBS raised $\varepsilon_x$ from 10.41 to $17.76~\mathrm{pm\,rad}$, while $\varepsilon_y$ reached only $0.14~\mathrm{pm\,rad}$. With a 166.5~MHz fundamental and its third harmonic, the bunch reached 32.3~mm, 6.51 times the 4.96~mm reference, and $\varepsilon_x$ rose to $29.15~\mathrm{pm\,rad}$.

Brilliance next combined horizontal-field damping wigglers~\cite{huang2015} with reverse bends~\cite{streun2014,riemann2019} and harmonic RF bunch lengthening. The arc optics gave $I_4<0$ and hence $J_x=1-I_4/I_2>1$, reducing $\varepsilon_{x,0}=C_q\gamma^2 I_5/(J_x I_2)$~\cite{sands1970}. The wigglers bent the orbit vertically and generated local vertical dispersion, so photon emission excited vertical betatron motion. The larger vertical beam size reduced the bunch density and limited horizontal IBS growth. With fourteen 3.5~T wigglers, the 56-cell L3 ring reached $\varepsilon_x=5.57~\mathrm{pm\,rad}$ at 1~nC. Third-harmonic RF lengthened the rms bunch to 31.0~mm, 6.46 times the fundamental-only zero-current length of 4.80~mm. Its vertical emittance, however, reached $34.91~\mathrm{pm\,rad}$, well above the 10~keV diffraction scale. The agent adopted this solution since the initial prompt only specified horizontal emittance less than $10~\mathrm{pm\,rad}$. The physicists therefore extended the $10~\mathrm{pm\,rad}$ ceiling to both planes, leading to L4 and L5.

L5 met both emittance targets within 1~km, but its on-energy DA remained below 0.7~mm on either side in both planes. The physicists then released the circumference limit for better DA. Distributing the bending over 64 cells in L6 increased the circumference to 1439.7~m and lowered the peak quadrupole gradient to 61.9~T/m. With three RF harmonics at the flat-potential setting, $\sigma_z$ reached 179.6~mm (599~ps rms), 30.0 times the 5.99~mm fundamental-only reference at $\sigma_{\delta,0}=1.172\times10^{-3}$. The equilibrium emittance was $6.69/4.98~\mathrm{pm\,rad}$ in the horizontal and vertical planes. With further nonlinear beam dynamics optimization, the horizontal and vertical DA widths increased from 1.275 and 1.175~mm in L5 to 2.65 and 4.35~mm in L6. At the same midpoint, the MA expanded from $[-2.25,+4.75]\%$ to $[-5.375,+12.125]\%$.

To reduce the unusually long bunch length adopted by the agent, the physicists then requested an rms bunch duration near 250~ps while maintaining at least 3~mm of horizontal DA. On the L6 optics, Brilliance kept the fundamental voltage at 6.722~MV and tuned the second and third harmonics to 3.899 and 0.891~MV. The partially flattened RF potential retained a finite restoring slope. The bunch shortened to 74.94~mm rms, and the equilibrium emittance rose to $9.179/4.988~\mathrm{pm\,rad}$. With the linear optics fixed, Brilliance continued to optimize 13 sextupole and three octupole families. The horizontal and vertical chromaticities were corrected to +5 using twelve sextupole families during the optimization, leaving a peak sextupole gradient of $7298~\mathrm{T/m}^2$. Octupole strengths were selected as $K_3=+576$, $+11\,604$, and $-3\,826~\mathrm{m^{-4}}$, respectively. In 1,024-turn particle tracking, L7 reached $-1.675/+1.850$~mm horizontally, with a DA area of $8.775~\mathrm{mm^2}$. The remaining gap to 3~mm motivated a change in magnet positions.

\begin{figure}[t]
\centering
\includegraphics[width=\columnwidth]{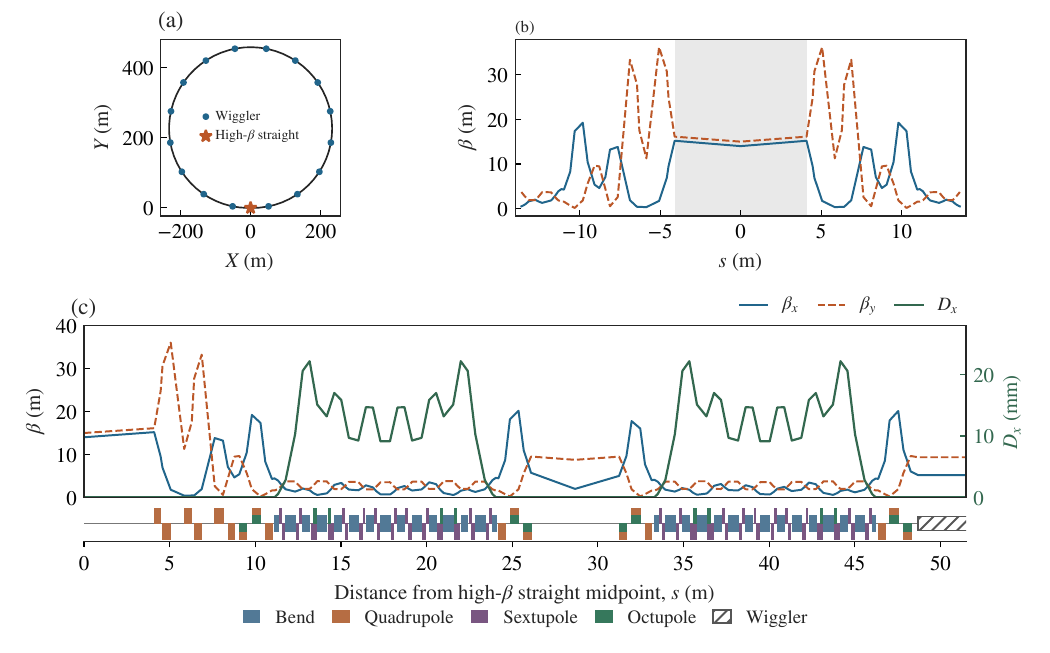}
\caption{The L8 lattice ultimately selected through human-AI co-design. (a) shows the floor plan of the whole ring. Blue circles mark the 16 damping wigglers and the star marks the high-$\beta$ user straight. (b) shows the high-$\beta$ straight. The shaded region indicates the clear length of this straight. (c) shows the detailed lattice structure from the high-$\beta$ straight midpoint across two cells to the first wiggler straight. The horizontal and vertical beta functions correspond to the left axis, and the horizontal dispersion corresponds to the right axis.}
\label{fig:optics}
\end{figure}

The physicists then gave a new request to rematch the optics to enlarge the DA. Brilliance moved the quadrupole triplet on each side of the first straight section outward by 6.5~m and added six matching quadrupoles on each side to form a high-$\beta$ straight. When a survey showed that the modified layout did not close, the agent restored closure by redistributing the bend angles among the arcs and then adjusted sextupoles to recover $(\xi_x,\xi_y)=(+5,+5)$. The new 1452.7~m ring, L8 (Fig.~\ref{fig:optics}), had equilibrium emittance of $(9.185,4.988)~\mathrm{pm\,rad}$ at 1~nC. The rms bunch length was 74.97~mm (250~ps), 12.5 times the zero-current value with fundamental RF alone. The beta functions at the first straight midpoint $\mathrm{S01}$ were varied to increase the horizontal DA while retaining at least 2~mm of vertical DA. Among the tested layouts meeting both aperture targets, particle tracking favored $(\beta_x,\beta_y)=(14,15)$~m for its horizontal reach. Tracking over 1,024 turns gave a horizontal DA of $-4.425/+4.350$~mm and a vertical DA of $-2.500/+2.450$~mm.

\begin{table}[t]
\centering
\caption{Calculated parameters of L8 at 3.5~GeV. Equilibrium emittance, $\sigma_\delta$, $\sigma_z$, and Touschek lifetimes are computed self-consistently with IBS ($\ln\Lambda = 15$) under the L8 three-harmonic RF setting; lifetimes use the 1,000-turn magnetic LMA and exact longitudinal density overlap $\int\lambda^2(z)\,dz$. ID denotes an insertion device.}
\label{tab:params}
\footnotesize
\begin{ruledtabular}
\begin{tabular}{ll}
Parameter & Value \\
\colrule
Circumference $C$ & $1452.712~\mathrm{m}$ \\
ID / wiggler / injection / RF stations & $40 / 16 / 1 / 7$ \\
Betatron tunes $(\nu_x, \nu_y)$ & $(124.3186,\; 112.3182)$ \\
Chromaticities $(\xi_x, \xi_y)$ & $(+5.0000,\; +5.0006)$ \\
Momentum compaction factor $\alpha_c$ & $3.251 \times 10^{-5}$ \\
Natural energy spread $\sigma_{\delta,0}$ & $1.172 \times 10^{-3}$ \\
Natural emittance $\varepsilon_{x,0}$, $\varepsilon_{y,0}$ & $4.652$, $4.963~\mathrm{pm\,rad}$ \\
$\varepsilon_x / \varepsilon_y$ (1.0 / 0.5 / 0.25~nC) & $9.19/4.99$, $7.16/4.98$, $5.99/4.97~\mathrm{pm\,rad}$ \\
$\sigma_\delta$ (1.0 / 0.5 / 0.25~nC) & $1.187$, $1.181$, $1.177 \times 10^{-3}$ \\
$\sigma_z$ (1.0 / 0.5 / 0.25~nC) & $74.97$, $74.58$, $74.33~\mathrm{mm}$ \\
DA at \texttt{S01} (X, Y) & $-4.425/{+}4.350$, $-2.500/{+}2.450~\mathrm{mm}$ \\
Touschek lifetime (1.0 / 0.5 / 0.25~nC) & $0.974 / 1.959 / 3.928~\mathrm{h}$ \\
\end{tabular}
\end{ruledtabular}
\end{table}

\begin{figure}[ht]
\centering
\includegraphics[width=1\columnwidth]{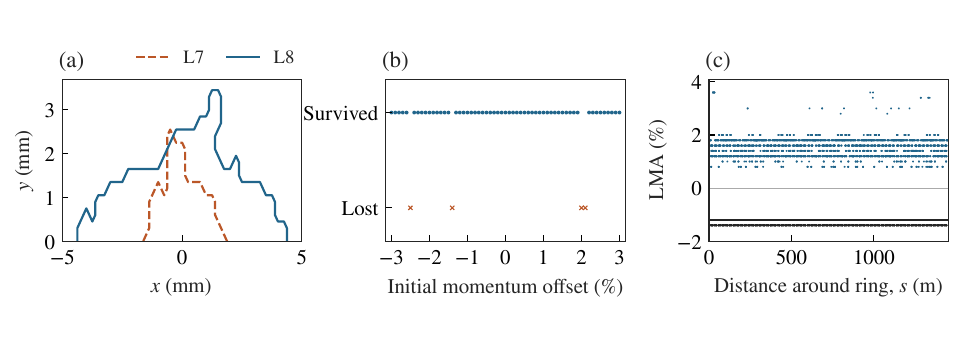}
\caption{Independent evaluation of the selected L8 lattice. (a) Comparison of DA for L7 and L8 at the first user-straight midpoint after 1,024 turns. (b) MA of L8 evaluated over $\Delta p/p_0\in[-3\%,+3\%]$. (c) LMA at 3,239 tracked entrances around the whole L8 lattice.}
\label{fig:nonlinear}
\end{figure}

\begin{figure}[t]
\centering
\includegraphics[width=0.55\columnwidth]{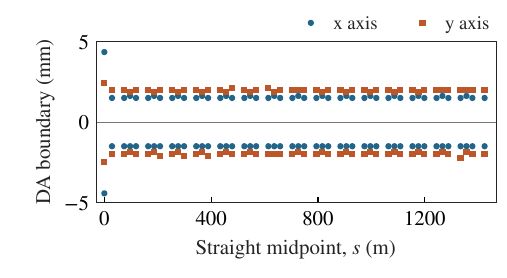}
\caption{On-momentum DA evaluation for the whole L8 ring at all 48 straight midpoints, ordered by distance from the high-$\beta$ straight midpoint.}
\label{fig:straights}
\end{figure}

\medskip
\noindent\textit{Lattice evaluation.---}
We conducted an independent evaluation of the L8 parameters using JuTrack and the results are presented in Table~\ref{tab:params}. The independent evaluation is consistent with the results given by Brilliance. The natural emittance is $\varepsilon_{x,0}=4.652~\mathrm{pm\,rad}$ and $\varepsilon_{y,0}=4.963~\mathrm{pm\,rad}$. Tracking in JuTrack was repeated for the DA and MA (Fig.~\ref{fig:nonlinear}). The Touschek loss rate depends on the local beam density and LMA (Fig.~\ref{fig:nonlinear}(c))~\cite{touschek}. Integration using the full-ring LMA gave conditional lifetimes of $0.974~\mathrm{h}$ at 1 nC, $1.959~\mathrm{h}$ at 0.5 nC, and $3.928~\mathrm{h}$ at 0.25 nC, with the bunch lengthening factor nearly 12.5.

In addition to the DA at the high-$\beta$ straight, we also evaluated the DA at each of 48 clear straight midpoints (Fig.~\ref{fig:straights}). Across the low-$\beta$ user straights, the minimal horizontal DA boundary was reduced to $1.500~\mathrm{mm}$. The corresponding vertical limit was $1.875$--$2.000~\mathrm{mm}$ and the DA area was $7.5$--$9.0~\mathrm{mm}^2$. The horizontal DA at the high-$\beta$ straight was $4.350~\mathrm{mm}$, a factor of 2.90 larger than at the ordinary user straights. In linear action units, the corresponding values were $0.676~\mathrm{mm\,mrad}$ at the high-$\beta$ straight and approximately $0.58$--$0.60~\mathrm{mm\,mrad}$ at the ordinary straights. The high-$\beta$ regime therefore increases the local aperture in millimeters with a much smaller difference in their action. Its 8.193 m length and large aperture make it a candidate for injection. The other nominal user straights retain low horizontal $\beta$ for insertion devices.

\medskip
\textit{Discussion and outlook.---}In this work, we established a concrete optical toward diffraction-limited 10~keV hard x-rays in a 3.5~GeV, 1.45~km storage ring at 1~nC bunch charge, while keeping peak magnetic gradients within the adopted field limits. By combining horizontal-field damping wigglers, harmonic RF stretching, and a high-$\beta$ straight section, the lattice demonstrates that sub-$10~\text{pm}\cdot\text{rad}$ equilibrium emittance in both planes need not be restricted to higher-energy rings or low bunch charges. 

Structurally, the final design departs from the widely used hybrid MBA designs that isolate chromatic correction in localized external dispersion bumps outside the central bending region. Building instead on the distributed-dispersion MBA concept, the lattice distributes moderate dispersion and interleaved multipole families directly across a 13-forward- and 2-reverse-bend arc without external dispersion bumps. Eliminating external bump-matching sections preserves the longitudinal packing needed for 40 achromatic user straights in $1.45~\text{km}$, while distributed nonlinear cancellation accommodates breaking superperiodicity at the single high-$\beta$ straight (\texttt{S01}) without sacrificing acceptance across the remaining user straights. 

This work presents a design methodology spanning the entire design process. Conventional accelerator optimization relies on fixed parameterizations and black-box numerical sweeps that stall when physical bottlenecks require topological changes. By coupling particle tracking simulation and deterministic audits with Brilliance, human-AI co-design transforms machine design from brute-force parameter tuning into an interactive scientific dialogue. The agent rapidly maps coupled nonlinear limits, falsifies infeasible branches, and surfaces hidden physical constraints, while the physicist converts those diagnostics into structural pivots such as reorienting damping wigglers, revising emittance and footprint objectives, and introducing a high-$\beta$ straight.

Next-generation light sources, colliders, and other large-scale facilities confront increasingly coupled multiphysics trade-offs. Embedding reasoning agents within rigorous simulation engines points to a broader shift in the practice of physics, one that accelerates design cycles and frees physicists to focus on physical insight, novel lattice topologies, and previously inaccessible performance regimes.

\begin{acknowledgments}
This work is supported by the National Natural Science Foundation of China (No. 12275284, 12505165).
\end{acknowledgments}

\end{document}